\documentclass[10pt]{article}
\usepackage[T1]{fontenc}
\usepackage[utf8]{inputenc}
\usepackage{lmodern}
\usepackage[margin=0.71in,top=0.76in,bottom=0.77in]{geometry}
\usepackage{amsmath,amssymb,booktabs,array,multirow}
\usepackage{graphicx}
\usepackage{authblk}
\usepackage{microtype}
\usepackage{xcolor}
\usepackage{hyperref}
\usepackage{natbib}
\usepackage{balance}
\usepackage{caption}
\usepackage{float}
\usepackage{placeins}

\hypersetup{
 colorlinks=true,
 linkcolor=blue!50!black,
 citecolor=blue!50!black,
 urlcolor=blue!50!black,
 pdftitle={Reassessing the Secular Period Change of Delta Cephei: Rotation and Numerical Resolution in Stellar Evolution Models},
 pdfauthor={Wafa Gull, Zuhoor Elahi, Christopher Sirola}
}
\newcommand{\dcep}{$\delta$~Cephei}
\newcommand{\Msun}{M_{\odot}}
\newcommand{\Rsun}{R_{\odot}}
\newcommand{\Pobs}{P_{\rm obs}}
\newcommand{\pdot}{\dot{P}}

\newcommand{\dyr}{\,{\rm s\,yr^{-1}}}
\title{Reassessing the Secular Period Change of $\delta$ Cephei:\\
Rotation and Numerical Resolution in Stellar Evolution Models}
\author[1,*]{Wafa Gull}
\author[1,2]{Zuhoor Elahi}
\author[1]{Christopher Sirola}
\affil[1]{Department of Physics and Astronomy, University of Southern Mississippi, Hattiesburg, MS, USA}
\affil[2]{Department of Physics, University of Karachi, Karachi, Pakistan}
\affil[*]{Corresponding author: \href{mailto:wafa.gull@usm.edu}{wafa.gull@usm.edu}}
\date{}
\begin{document}
% Full-width title and abstract, two-column article body.
\twocolumn[{\begin{@twocolumnfalse}
\maketitle
\begin{abstract}
We examine the numerical robustness of evolutionary period-change predictions
for the prototype classical Cepheid $\delta$~Cephei using rotating MESA
structures and GYRE fundamental radial-mode periods. In a controlled,
wind-free $5.23\,M_\odot$ family, nominal-resolution rotation sequences
bracket the adopted observed $\dot P=-0.100600$ s yr$^{-1}$, but a direct
simulation at the interpolated rotation fraction 0.1522 fails to reproduce
that estimate. Independent full-track refinement of the MESA timestep
coefficient from 1.0 to 0.5 shifts the seven-model blueward derivative
from $-0.126409$ to $-0.254749$ s yr$^{-1}$, much more than the tested
mesh-only refinement ($-0.134093$ s yr$^{-1}$); a stronger combined
refinement gives $-0.322280$ s yr$^{-1}$. Analysis of the evolutionary histories
show that the five full-track models have similar radii
($44.755$--$44.776\,R_\odot$) at the observed-period crossing but markedly
different evolutionary contraction rates. Across age-matched local fits,
the radius term contributes about 87\% of the logarithmic period decline,
with the remainder from the evolving effective pulsation constant.
A separate set of 292 GYRE solutions on 73 fixed structures finds
GL4--GL6 period differences no greater than $0.0053$ s, much smaller
than the evolutionary-track variations. We present distinct diagnostics
of HR-diagram morphology, period trajectories, internal-state changes,
local fitting sensitivity, and pulsation-solver accuracy. Neither
full-track MESA convergence nor a unique initial-rotation constraint has
yet been established; the simulations quantify numerical sensitivity
rather than a measured stellar rotation rate.
\end{abstract}
\vspace{1.0em}
\end{@twocolumnfalse}}]

\section{Introduction}\label{sec:intro}
Classical Cepheids couple pulsational observables to the evolutionary
structures of intermediate-mass stars. Their period--luminosity relation
underpins a key branch of the extragalactic distance scale
\citep{Leavitt1912,Pietrzynski2019}. Conversely, a slowly changing period
can diagnose the stellar crossing of the instability strip and therefore
provides a different constraint on the underlying evolutionary model
\citep{Turner2006,Engle2014}.

The prototype \dcep\ has a well-established declining secular period.
\citet{Engle2014} reported
$\pdot=-0.1006\pm0.0002\dyr$ from their compilation of photometric timing
measurements. This observational uncertainty is associated with that
particular timing analysis; it does not account for all uncertainties in
stellar evolutionary modeling. We adopt $\Pobs=5.366531\,$d, the working
period adopted in this study and in previous work
\citep{ElahiGull2026OC,ElahiGull2026AAVSO}.

Rotation changes the internal structure, mixing, composition profile,
main-sequence lifetime, and blue-loop development of intermediate-mass stars
\citep{Ekstrom2012,Georgy2013,Anderson2014,Anderson2016}. Because an
observed period may be crossed on both blueward and redward branches, the
sign and magnitude of $\pdot$ are important discriminants.
Existing work has also emphasized mass loss and related uncertainties in
Cepheid period evolution \citep{Neilson2012Polaris,Neilson2012Classical}.
Observational evidence for circumstellar matter around \dcep\ argues
against treating the wind-free assumption as a complete physical picture
\citep{Marengo2010}; period fluctuations may also contain nonsecular
components \citep{Neilson2014Jitter}.

\citet{ElahiGull2026OC} used nonrotating,
no-wind MESA tracks with a fixed pulsation constant $Q$, finding an
imperfect period-change match. The present study is distinct: we use
rotating background stellar structures, derive fundamental-mode periods
from a GYRE eigenvalue calculation, and quantify the numerical stability
of the resulting $\pdot$. Complementary work on observed-light-curve
morphology, hybrid pulsation reconstruction, opacity sensitivity, and
nonlinear MESA--RSP models supplies valuable observational and physics
context, but does not replace the evolutionary convergence tests undertaken
here \citep{ElahiGull2026SPIPS,ElahiGull2026OPAC,ElahiGull2026RSP,
ElahiGull2026BANDS,ElahiGull2026FOURIER}.

Our guiding question is whether a seemingly excellent simultaneous fit to
$P$ and $\pdot$ can be used to infer the initial stellar rotation when the
underlying evolutionary solution has not been shown to converge.

\section{Physical and numerical framework}\label{sec:methods}
\subsection{Observational benchmarks}
The working period and secular derivative adopted here are not a new
measurement. Published estimates depend on the observing interval,
pulsation ephemeris, adopted distance, and treatment of the atmosphere.
The compilation in \citet[Table~1]{Matthews2012} gives a mean radius of
$44.5\,\Rsun$, mean effective temperature of $5910$ K, and an approximate
mean luminosity of $2000\,L_\odot$. The SPIPS analysis of
\citet[Table~3]{Merand2015} gives a cycle-averaged radius of $43.0\,\Rsun$
for an adopted distance of 274 pc and a fitted period derivative of
$-0.069\pm0.033\dyr$. We retain the Engle et al. timing result as our
primary derivative benchmark, rather than combine measurements made
with different methods into an artificial joint likelihood.
Table~\ref{tab:obs} lists the contextual benchmarks alongside the
predicted range for the five full-track models at their blueward
observed-period crossings. The range describes numerical variation,
not a confidence interval. The equilibrium-model surface properties
are not identical to phase-averaged observables of a pulsating star.

\begin{table*}[t]
\centering
\caption{Adopted observational context and modeled blueward-crossing quantities. The Matthews et al. values are compiled means; the SPIPS radius assumes the adopted distance. Dashes denote quantities not used from that source, rather than zero. Model ranges are not statistical uncertainties.}
\label{tab:obs}\small
\begin{tabular}{@{}lrrrr@{}}
\toprule
Source & $R/R_\odot$ & $T_{\rm eff}$ (K) & $L/L_\odot$ & $\dot P$ (s/yr) \\
\midrule
\citet{Matthews2012} & 44.5 & 5910 & $\sim2000$ & --- \\
\citet{Merand2015} & 43.0 & --- & --- & $-0.069\pm0.033$ \\
\citet{Engle2014} & --- & --- & --- & $-0.1006\pm0.0002$ \\
Five full-track models & 44.755--44.776 & 5830--5847 & 2085--2112 & $-0.322280$ to $-0.126409$ \\
\bottomrule
\end{tabular}
\end{table*}

\subsection{Evolutionary calculations}
We evolve a controlled $5.23\,\Msun$ model family using MESA, with
$Z=0.014$, $Y=0.28$, and a core-overshoot parameter
$f=0.019$. MESA and its implemented numerical physics have been
extensively described in the code-series literature
\citep{Paxton2011,Paxton2013,Paxton2015,Paxton2018,Paxton2019,Jermyn2023}.
In the present rotation-calibration family the model winds are disabled,
allowing the changes attributed to numerically refined tracks to be
separated from wind effects. The nominal initial rotation fraction is
$\Omega_{\rm init}/\Omega_{\rm crit}$, with the surface rotation checked near the zero-age main sequence. For the detailed convergence study, this
initial fraction is held at $0.1522$.

As with other stellar evolution calculations, the models depend on
composition, equations of state, opacity and nuclear-rate choices.
Relevant foundational treatments include
\citet{Kippenhahn2012,Salaris2005} and solar-composition
\citep{Asplund2009}, opacity \citep{Iglesias1996,Ferguson2005}, and nuclear
reaction-rate \citep{Angulo1999,Cyburt2010} references. These citations
provide physical context; they do \emph{not} certify that every one of
those specific tables or networks was activated in our runs. The specific microphysical tables and reaction network used in the
calculations are determined by the MESA input files and code version.

\subsection{Pulsation modes}
At sampled evolutionary structures, we compute linear adiabatic radial
periods with GYRE \citep{Townsend2013}. We select the fundamental radial
mode using the indices $(\ell,n_{\rm pg},n_{\rm p},n_{\rm g})=(0,1,1,0)$
and set $P=1/\nu$ for the frequency expressed in cycles per day.
The stellar equilibrium includes rotation-induced structural differences,
but no explicit direct rotational eigenfrequency correction is included
in the pulsation calculations. The computations do not constitute
nonlinear pulsation simulations.

\subsection{Period crossings and derivatives}
We locate the intersections of the calculated period curve with
$\Pobs=5.366531\,$d. A crossing with negative local derivative is called
``blueward'' and one with positive derivative ``redward'' in the
investigated blue-loop portion of the evolutionary sequence. The labels
should be verified against the temperature and internal-state histories,
not inferred from the period curve in isolation.

Local period derivatives are estimated by a quadratic approximation to
$P(t)$ around a sampled crossing, with the nominal result using seven
neighboring evolutionary structures. Converting from days per Myr to
seconds per year gives
\begin{equation}\label{eq:conversion}
 \pdot\,[{\rm s\,yr^{-1}}]
 = \frac{86400}{10^{6}}\,
 \frac{dP\,[{\rm d}]}{dt\,[{\rm Myr}]}\,.
\end{equation}
Five-, seven-, nine-, and eleven-point fits provide a local sensitivity
diagnostic. Their spread is not equivalent to a statistical uncertainty.
We similarly check the sampled minimum period and confirm that the
observed-period crossing brackets are present. Dense output is essential:
coarse pulsation-period minima previously differed materially from their
densely sampled counterparts.

\subsection{Evolutionary state and period--radius decomposition}
For the full-track resolution experiments, we use the MESA
evolutionary histories to interpolate $T_{\rm eff}$, $L$,
$R$, central helium abundance $Y_{\rm c}$, and surface rotation to the
seven-model blueward $P=P_{\rm obs}$ crossing age. The stellar-state
values quoted below are \emph{model outputs}, not observational fits.
We use stellar age, rather than MESA model number, to compare independent
tracks; no common instability-strip boundary is imposed on the HR plot.

To diagnose which structural quantity participates in the changing
period, define the \emph{effective} pulsation constant
\begin{equation}\label{eq:Q}
  Q_{\rm eff}=P\left(\frac{M/M_\odot}{(R/R_\odot)^3}\right)^{1/2}.
\end{equation}
The logarithmic identity
\begin{equation}\label{eq:kinematics}
\frac{d\ln P}{dt}=\frac{d\ln Q_{\rm eff}}{dt}
 +\frac{3}{2}\frac{d\ln R}{dt}-\frac{1}{2}\frac{d\ln M}{dt}
\end{equation}
separates the radial contraction term from changes in $Q_{\rm eff}$.
For each full-track sequence, we use the same quadratic age fit for
$\ln P$, $\ln R$, $\ln Q_{\rm eff}$, and $\ln M$ over a symmetric
$\pm0.08$-Myr interval around the blueward crossing. Such age-matched
fits do not necessarily coincide with the seven-\emph{model} derivative
in Table~\ref{tab:fulltrack}. Equation~\ref{eq:kinematics} is
kinematic; its components cannot alone establish the physical cause of
an evolutionary-resolution discrepancy.

\subsection{Resolution experiments}
All models preserve the same intended physical prescription while
modifying numerical controls. In the local-resolution experiment, refinements begin from the same
saved stellar structure (model 2150), isolating sensitivity to resolution
during the subsequent evolution. In the full-track experiments, the
resolution controls are applied from the start of each independent
evolutionary sequence; dense output is obtained by restarting from a
saved structure belonging to that sequence.
For this reason, MESA model numbers are not compared across tracks as
though they identify the same physical age or structure.

We express temporal and spatial resolution using the MESA
\texttt{time\_delta\_coeff} and \texttt{mesh\_delta\_coeff} controls. Smaller
values request a stricter timestep or spatial mesh, respectively; actual
step selection is also subject to other limits and retries. Full-track
experiments are summarized in Table~\ref{tab:fulltrack}. The local
experiments are collected in Table~\ref{tab:local}.

For the fixed-structure solver test, GYRE numerical settings are varied
on identical MESA profiles drawn from three evolutionary sequences. The Magnus GL2, GL4,
and GL6 integration schemes are compared at otherwise fixed inputs;
a fourth configuration changes nominal GYRE grid weights and scan
density. For each pulsation calculation, the stellar profile, numerical settings,
mode identification and period are recorded. File checksums verify that
the input structure remains unchanged. No additional stellar evolution
is performed in this experiment.

\section{Results}\label{sec:results}
\subsection{Baseline rotation sweep}
At the original numerical settings, the stellar family includes blueward
period crossings for initial rotation fractions from 0.10 through 0.16,
whereas the sampled period minimum for the 0.20 case stays above the
adopted observed period. Table~\ref{tab:rot} lists the dense sampled
minima and seven-model blueward derivatives.

\begin{table}[t]
\centering\caption{Dense baseline rotation sweep. The derivative is evaluated
at $P=P_{\rm obs}$ on the decreasing-period branch; ``---'' means no
crossing was found.}
\label{tab:rot}\footnotesize
\begin{tabular}{@{}r r r@{}}
\toprule
$\Omega_{\rm init}/\Omega_{\rm crit}$ & $P_{\rm min}$ (d) & $\pdot_{\rm blue}$ (s/yr)\\
\midrule
0.1000 & 5.237890 & $-0.208063$\\
0.1500 & 5.325790 & $-0.109120$\\
0.1522 & 5.312383 & $-0.126409$\\
0.1550 & 5.338438 & $-0.089336$\\
0.1600 & 5.347643 & $-0.074553$\\
0.2000 & 5.415930 & ---\\
\midrule
Observed & 5.366531 & $-0.100600$\\
\bottomrule
\end{tabular}
\end{table}

\begin{figure*}[!tbp]
\centering
\includegraphics[width=0.91\textwidth]{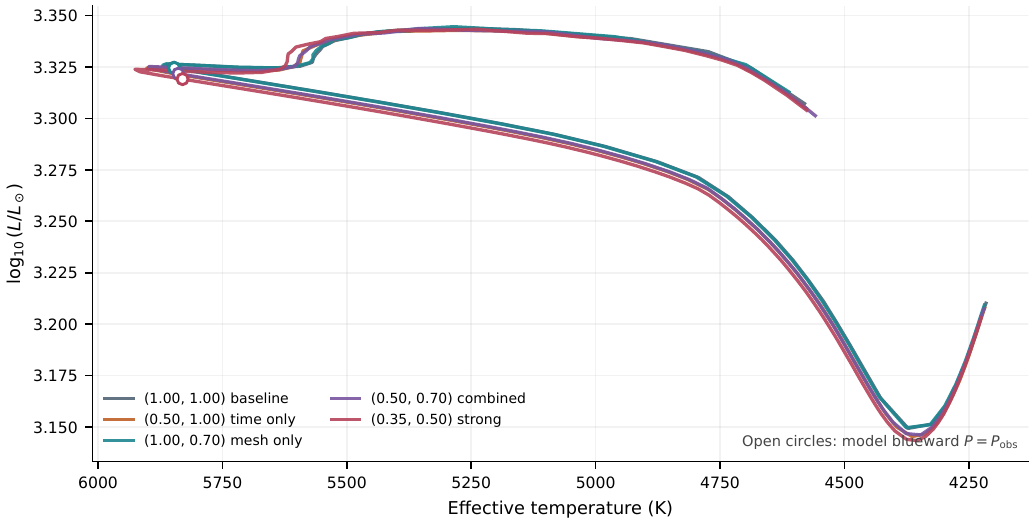}
\caption{HR-diagram blue-loop portions of the five independently
calculated $\Omega_{\rm init}/\Omega_{\rm crit}=0.1522$ tracks. Open
circles indicate each model's \emph{blueward} crossing of the adopted
observed period, located by the seven-model quadratic fit and
interpolated in the densely sampled evolutionary histories. The paths are
stellar-model predictions; no empirical instability-strip boundaries
or independent observational error region are assumed. The curve
labels give the MESA (time, mesh) coefficients.}
\label{fig:hr}
\end{figure*}

\begin{figure}[!tbp]
\centering
\includegraphics[width=\columnwidth]{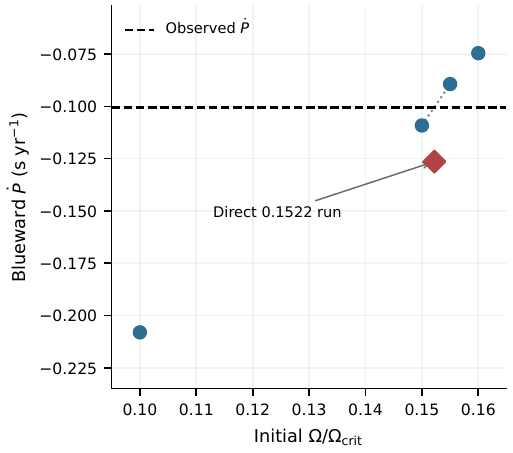}
\caption{Nominal-resolution blueward $\dot P$ versus initial rotation.
The red diamond is the directly evolved 0.1522 experiment: it fails
the interpolation suggested by the 0.150 and 0.155 points. The dashed
line is the adopted observed derivative. Connecting the two nearby
calibration points for illustration does not imply a continuous,
numerically converged relationship.}
\label{fig:rotation}
\end{figure}

A linear interpolation of the $\dot P$ values between the 0.150 and
0.155 models suggests $\Omega_{\rm init}/\Omega_{\rm crit}\simeq0.15215$.
Yet the independently evolved 0.1522 run produces
$\pdot=-0.126409\dyr$, rather than the interpolated
$-0.100600\dyr$. Hence a precise initial-rotation calibration based on
this nominal-resolution model family is unjustified. This disagreement motivates
explicit numerical-resolution studies rather than another interpolation.

\subsection{Post-checkpoint numerical sensitivity}
The fixed-checkpoint experiment changes only the numerical controls
after restarting from model 2150. Relative to the unrefined
$P_{\min}=5.312383\,$d and $\dot P_{\rm blue}=-0.126409\dyr$,
all three tested refinements shift both quantities (Table~\ref{tab:local}).
The combined local refinement changes $P_{\rm min}$ by $-0.029714\,$d
and $\dot P$ by $-0.041989\dyr$. Since the checkpoint itself remains
unrefined, this tests sensitivity of the later evolution but does not
establish end-to-end convergence.

\begin{table}[t]
\centering
\caption{Local numerical-resolution experiment at initial rotation
0.1522. All sequences share the same initial restart structure. Time
and Mesh denote the dimensionless MESA timestep and mesh coefficients.}
\label{tab:local}\footnotesize
\begin{tabular}{@{}rrr r@{}}
\toprule
Time & Mesh & $P_{\rm min}$ (d) & $\pdot_{\rm blue}$ (s/yr)\\
\midrule
1.00 & 1.00 & 5.312383 & $-0.126409$\\
0.50 & 1.00 & 5.289134 & $-0.157474$\\
1.00 & 0.70 & 5.299307 & $-0.145268$\\
0.50 & 0.70 & 5.282669 & $-0.168397$\\
\bottomrule
\end{tabular}
\end{table}

\subsection{Independent full-track refinement}
Independent end-to-end sequences show larger shifts. At coefficients
$(t,m)=(0.50,0.70)$, the minimum period is $5.198202\,$d and the
seven-model blueward period derivative is $-0.249900\dyr$.
Further refinement to $(0.35,0.50)$ gives $5.106943\,$d and
$-0.322280\dyr$. Both tracks retain observed-period crossings.
Compared with the common baseline, the changes are too large to support
a precise interpretation of the original rotation fit. The direction of
these changes also cannot by itself establish an asymptotic numerical
trend: only a finite sequence of resolution settings has been examined.

\begin{figure*}[!tbp]
\centering
\includegraphics[width=0.91\textwidth]{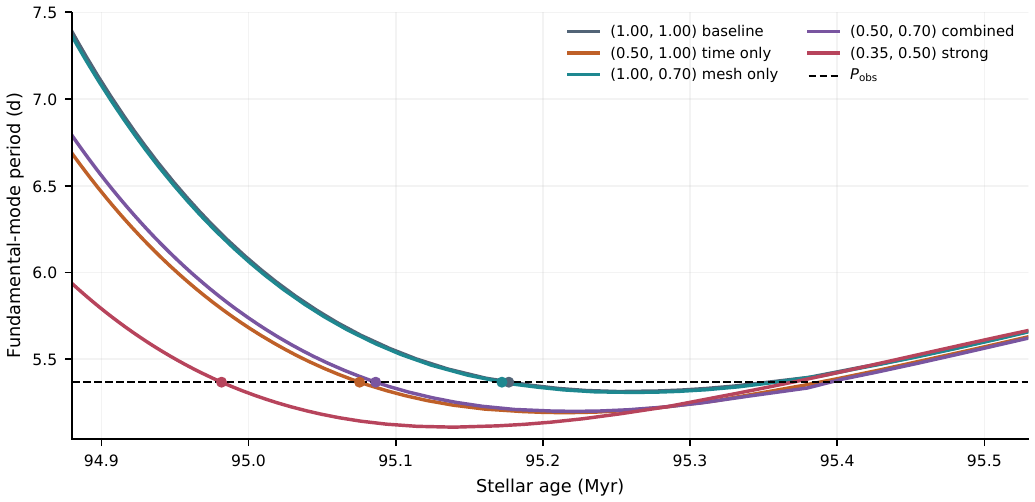}
\caption{Dense fundamental radial-mode period versus physical stellar
age for all five independent full-track resolution settings at initial
rotation 0.1522. The horizontal dashed line is $P_{\rm obs}$. Colored
points mark the modeled blueward crossings. The curves are\emph{ not}
registered by MESA model number; their different ages and minima
reveal sensitivity of the evolutionary trajectory to resolution.}
\label{fig:curves}
\end{figure*}

\subsection{Separating timestep and mesh effects}
The two-factor resolution experiment consists of the original
$(1.0,1.0)$ calculation, a time-only refinement $(0.5,1.0)$, a
mesh-only refinement $(1.0,0.7)$, and the earlier combined refinement
$(0.5,0.7)$. The values are presented in Table~\ref{tab:fulltrack}.

\begin{table*}[t]
\centering
\caption{Independent full-track numerical-sensitivity experiment at
$M=5.23\,\Msun$ and $\Omega_{\rm init}/\Omega_{\rm crit}=0.1522$.
Periods are densely sampled fundamental radial GYRE periods. The listed
$\pdot$ is the nominal seven-model blueward fit at the observed period.}
\label{tab:fulltrack}\small
\begin{tabular}{@{}lccrr@{}}
\toprule
Full-track experiment & \texttt{time\_delta\_coeff} & \texttt{mesh\_delta\_coeff} & $P_{\rm min}$ (d) & $\pdot_{\rm blue}$ (s/yr)\\
\midrule
Baseline & 1.00 & 1.00 & 5.312382780 & $-0.126408859$\\
Time-only & 0.50 & 1.00 & 5.190599284 & $-0.254749376$\\
Mesh-only & 1.00 & 0.70 & 5.307426794 & $-0.134092741$\\
Combined & 0.50 & 0.70 & 5.198201716 & $-0.249899682$\\
Stronger combined & 0.35 & 0.50 & 5.106943113 & $-0.322279821$\\
\bottomrule
\end{tabular}
\end{table*}

The timestep-only change has
\begin{equation}
\Delta_t \pdot=-0.128340517\dyr,
\end{equation}
whereas the mesh-only refinement changes the rate by
\begin{equation}\Delta_m\pdot=-0.007683882\dyr.\end{equation}
This makes the timestep-control response approximately 16.7 times
larger than the mesh-control response over the particular tested step;
it is \emph{not} a universal relative error estimate.

\subsection{Non-additive numerical interaction}
Writing $F(t,m)$ for either diagnostic, the two-control interaction is
\begin{align}\label{eq:interaction}
\Delta_{tm}F ={}& F(0.5,0.7)-F(0.5,1.0)\nonumber\\
& -F(1.0,0.7)+F(1.0,1.0).
\end{align}
The interaction is $+0.012558418$ d for $P_{\rm min}$. For the
blueward derivative it is $+0.012533576$ s yr$^{-1}$. The mesh refinement
makes $\dot P$ more negative at time coefficient 1.0 but slightly less
negative at time coefficient 0.5. Therefore, changing timestep and mesh
controls cannot be modeled by a simple sum of two independent numerical
corrections.

\begin{figure*}[!tbp]
\centering
\includegraphics[width=0.94\textwidth]{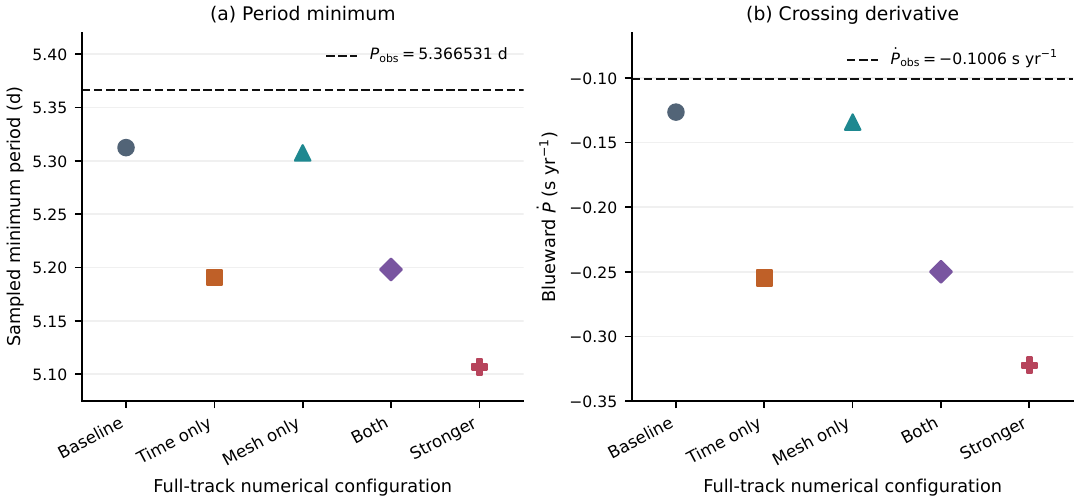}
\caption{Joint numerical-control experiment on independently evolved
tracks: (a) densely sampled minimum period and (b) seven-model blueward
period derivative. The five settings are discrete experimental
configurations, displayed as unconnected points rather than as a
continuous sequence. The dashed horizontal references show the adopted observed period
($P_{\rm obs}=5.366531$ d) in panel (a) and observed period-change rate
($\dot P_{\rm obs}=-0.1006$ s yr$^{-1}$) in panel (b). The period
reference is a crossing criterion, not a measured period minimum. A simultaneous timestep--mesh refinement is not the sum
of the separate responses.}
\label{fig:factorial}
\end{figure*}

\subsection{Physical states and rates at the period crossing}
\begin{figure*}[!tbp]
\centering
\includegraphics[width=0.93\textwidth]{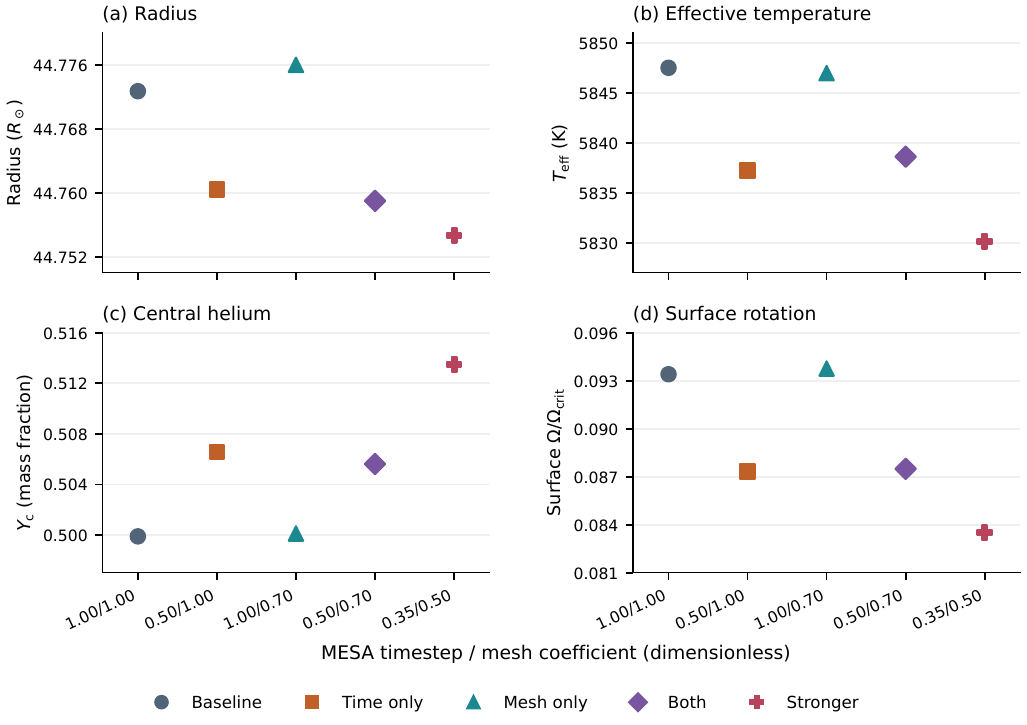}
\caption{Four complementary stellar-state diagnostics at the modeled
blueward $P=P_{\rm obs}$ crossing: radius, effective temperature,
central helium abundance, and surface rotation fraction. All points
are interpolated from the MESA evolutionary histories at each track's own
crossing age, not from identical MESA model indices. The horizontal
axis gives the dimensionless timestep/mesh coefficient pair. Colors
and marker shapes identify the five configurations in the common
legend; the surface rotation ratio is evaluated at the crossing and
is not the initial rotation fraction.}
\label{fig:structure}
\end{figure*}

The fixed-mass full-track models exhibit very different period
minima and $\dot P$ even though their stellar states at the \emph{same}
$P_{\rm obs}$ are similar (Fig.~\ref{fig:structure}). Interpolation
of the densely sampled MESA histories at the blueward crossing age
gives $R=44.755$--$44.776\,R_\odot$ and
$T_{\rm eff}=5830$--$5847\,$K (Table~\ref{tab:structure}).
The small radius range must \emph{not} be mistaken for independent
observational agreement: every crossing was selected by the same
period constraint. By contrast, the central helium abundance rises
from about 0.4999 to 0.5135 and the model surface rotation ratio falls
from about 0.0934 to 0.0835 across the baseline-to-stronger-refinement
comparison, consistent with evolutionary states no longer being
identical under refinement. Differences in the crossing age and the
rates of structural evolution are therefore critical diagnostics.

\begin{table*}[t]
\centering
\caption{Independent MESA-history quantities at the modeled blueward
$P=P_{\rm obs}$ crossing for $\Omega_{\rm init}/\Omega_{\rm crit}=0.1522$.
These are interpolated \emph{model values}, not observations or error
bounds. Time/mesh entries name numerical coefficients, and model
numbers are intentionally omitted.}
\label{tab:structure}
\small
\begin{tabular}{@{}lrrrrrr@{}}
\toprule
Time/mesh & Age (Myr) & $R/R_\odot$ & $T_{\rm eff}$ (K) & $L/L_\odot$ & $Y_{\rm c}$ & Surface $\Omega/\Omega_{\rm crit}$\\
\midrule
1.00 / 1.00 & 95.17686 & 44.7727 & 5847.5 & 2111.5 & 0.49988 & 0.09341\\
0.50 / 1.00 & 95.07549 & 44.7604 & 5837.2 & 2095.6 & 0.50657 & 0.08733\\
1.00 / 0.70 & 95.17218 & 44.7760 & 5847.0 & 2111.1 & 0.50011 & 0.09376\\
0.50 / 0.70 & 95.08640 & 44.7590 & 5838.6 & 2097.4 & 0.50561 & 0.08749\\
0.35 / 0.50 & 94.98166 & 44.7547 & 5830.1 & 2084.9 & 0.51348 & 0.08350\\
\bottomrule
\end{tabular}
\end{table*}

\begin{figure}[!tbp]
\centering
\includegraphics[width=\columnwidth]{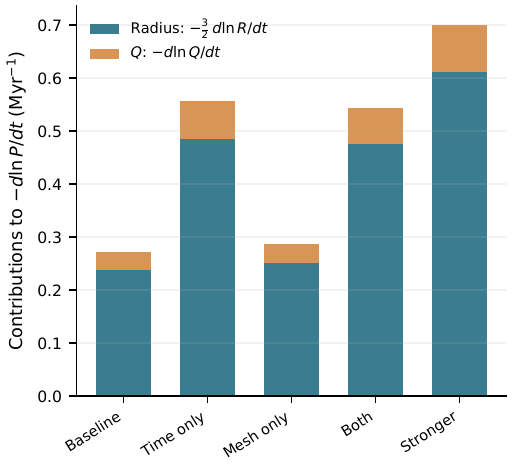}
\caption{Age-matched decomposition of the negative logarithmic
period derivative into contraction and effective-$Q$ contributions.
Every bar is derived from a quadratic fit over the \emph{same}
$\pm0.08$-Myr interval for $P$, $R$, and $Q_{\rm eff}$ within that
track; the mass term vanishes. These values should not be equated
numerically to the seven-model $\dot P$ fits in
Table~\ref{tab:fulltrack}.}
\label{fig:decomp}
\end{figure}

At matched physical-age intervals of $\pm0.08$ Myr, the decrease in
$P$ can be decomposed according to Eq.~\ref{eq:kinematics}. For all
five tracks, $\dot M$ is negligible because winds are disabled and
$M=5.23\,M_\odot$ remains fixed. The $\tfrac32 d\ln R/dt$ contribution
accounts for approximately 87.2--87.4\% of $d\ln P/dt$; the remainder
is associated with $d\ln Q_{\rm eff}/dt$ (Fig.~\ref{fig:decomp}).
For example, the baseline age-matched fit gives
$d\ln P/dt=-0.27085\,{\rm Myr}^{-1}$, including
$-0.23667\,{\rm Myr}^{-1}$ from radius evolution, whereas the
stronger-refinement track gives $-0.70044\,{\rm Myr}^{-1}$ with
$-0.61066\,{\rm Myr}^{-1}$ from radius evolution. The derivative
changes mostly because the \emph{rate} of contraction changes, not
because the stellar radius at $P_{\rm obs}$ changes greatly.
The decomposition is a numerical identity; it does not establish which
MESA control or physical process causes the different contraction rates.

\subsection{Dependence on local derivative fitting}
\begin{figure}[!tbp]
\centering
\includegraphics[width=\columnwidth]{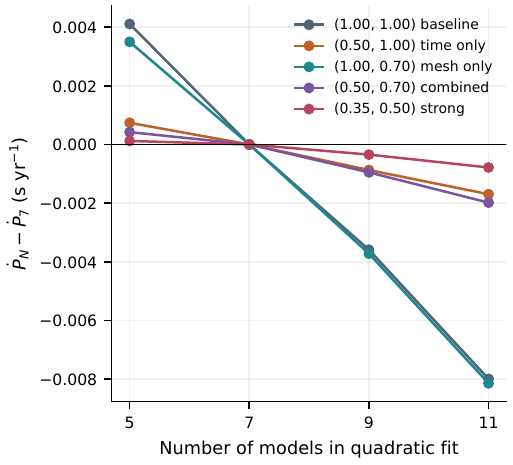}
\caption{Blueward local derivative from a quadratic fit using five,
seven, nine, or eleven consecutive structures, shown relative to the
seven-model result of the \emph{same} track. A fixed number of models
covers different physical-time spans at different MESA resolutions;
thus this plot characterizes extraction sensitivity, not a common
physical-age-window convergence test.}
\label{fig:fits}
\end{figure}

The extraction of $\dot P$ adds a separate methodological sensitivity.
At the baseline and mesh-only settings, five- to eleven-model blueward
fits span 0.01211 and 0.01165 s yr$^{-1}$, respectively. The same
spread narrows to 0.00244 and 0.00240 s yr$^{-1}$ in the
corresponding time-refined tracks, and to 0.00090 s yr$^{-1}$ in the
strongest numerical refinement (Fig.~\ref{fig:fits}). These
comparisons do \emph{not} hold the physical fitting window fixed, so
the trend partly reflects the altered MESA sampling cadence. It is
not a formal convergence rate or a statistical error estimate.

\subsection{Fixed-structure GYRE solver sensitivity}\label{sec:solver}
To isolate the numerical pulsation calculation from changes in the
stellar structure, we recalculated fundamental radial modes on 73
MESA structures drawn from the baseline $(1.0,1.0)$,
timestep-only $(0.5,1.0)$, and stronger combined refinement
$(0.35,0.5)$ sequences, respectively.
Each structure was solved using four GYRE settings: second-, fourth-,
and sixth-order Magnus schemes (GL2, GL4, GL6), and a GL4 run with
increased nominal spatial-grid weights and frequency-scan density.
The same stellar profile and radial mode identification were used
within each four-way comparison, yielding 292 GYRE solves.

\begin{table*}[t]
\centering
\caption{Sensitivity to the GYRE integration scheme on fixed stellar structures. Period columns give
the largest absolute difference across the indicated stellar profiles;
the final column gives the absolute change in the seven-model
\emph{blueward} period derivative between GL2 and GL4. These are
finite solver-setting differences, not statistical uncertainties.}
\label{tab:solver}
\small
\begin{tabular}{@{}lrrrr@{}}
\toprule
Stellar track & Structures & $\max|P_{\rm GL4}-P_{\rm GL2}|$ (s) &
$\max|P_{\rm GL6}-P_{\rm GL4}|$ (s) &
$|\Delta\dot P_{\rm GL4-GL2}|$ (s yr$^{-1}$) \\
\midrule
Baseline $(1.0,1.0)$ & 19 & 3.506168 & 0.005290 & $3.23378\times10^{-5}$ \\
Timestep-only $(0.5,1.0)$ & 25 & 3.562213 & 0.004420 & $1.91658\times10^{-5}$ \\
Stronger refinement $(0.35,0.5)$ & 29 & 0.818471 & 0.001425 & $2.43302\times10^{-6}$ \\
\bottomrule
\end{tabular}
\end{table*}

\begin{figure}[!tbp]
\centering
\includegraphics[width=\columnwidth]{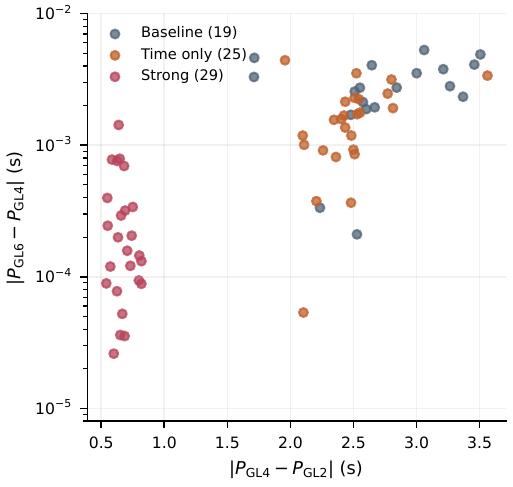}
\caption{Absolute period changes between second- and fourth-order
Magnus GYRE integrators on the horizontal axis, compared with the
fourth- to sixth-order differences on the vertical logarithmic axis,
for 73 fixed stellar structures. The higher-order differences are
millisecond-scale; no independent effective-grid convergence is implied.}
\label{fig:solver}
\end{figure}

GL4 and GL6 periods differ by no more than $0.0053\,$s among the
sampled structures, and the largest GL2-to-GL4 change in the
seven-model blueward $\dot P$ is $3.24\times10^{-5}$\,s\,yr$^{-1}$
(Table~\ref{tab:solver}). These differences are far smaller than the
$0.12834$\,s\,yr$^{-1}$ change obtained by refining the entire MESA
evolutionary track's timestep coefficient from 1.0 to 0.5
(Fig.~\ref{fig:solver}). Thus, the large period-change sensitivity
is not primarily attributable to the GYRE integration scheme for
these stellar structures.

The nominal grid-refinement configuration returns GL4 periods
identical to the standard GL4 values to within $10^{-9}$\,s.
Although its recorded input controls differ, the effective spatial
grid was not independently verified; consequently the result cannot
establish convergence under changes in the actual spatial grid
resolution. All 24 crossing derivatives in the solver comparison
were independently recalculated from the period data. Some redward
GL2 derivatives differ from estimates obtained with the original
fitting procedure despite unchanged periods. These differences reflect
the construction of the local fitting window rather than the choice
of pulsation integrator.

\section{Discussion}\label{sec:discussion}
\subsection{Interpretation of the apparent rotation agreement}
The baseline sweep brackets the observed $\dot P$ using a narrow interval
in initial rotation, but the independent rotation-0.1522 calculation
violates the interpolation prediction. Full-track resolution changes can
produce period-derivative shifts much larger than the difference between
the baseline models. Accordingly, the data support a \emph{numerical
sensitivity finding}, not a resolved measurement of $\Omega_{\rm init}$.

The observed $\dot P$ itself is well measured in the adopted timing study
\citep{Engle2014}, but the observed error bar is not comparable to a
numerical convergence error bar. We cannot attach a theoretical
$1\sigma$ uncertainty or a unique calibrated rotation to these runs.
The winds-off model also cannot exclude alternative physical solutions
with varying mass, composition, overshoot, wind prescription, or
pulsation physics. Such degeneracies are central to the broader
Cepheid-rotation literature \citep{Anderson2014,Anderson2016}.

\subsection{Origin of numerical sensitivity}
The full-track timestep-only experiment produces a much greater change
than the mesh-only experiment, suggesting that the time integration of
evolutionary structure or mixing is especially consequential in this
sampled family. This is a \emph{diagnostic observation}; we have not
isolated the physical mechanism or established that one numerical
integration regime is correct. In particular, changes in blue-loop
morphology, core helium abundance, and the age of the observed-period
crossing need physical-state comparisons rather than a match of MESA
model indices. A further full-track timestep ladder is needed before
any Richardson-type extrapolation or convergence order is defensible.

The fixed-structure experiment isolates the GYRE integration-scheme
contribution by solving
73 fixed structures with GL2, GL4 and GL6. The much smaller frequency
and blueward derivative differences strengthen the evidence that the
large effects in the preceding experiments arise mainly upstream,
in the evolution of the equilibrium stellar structures, rather than
in the specific GYRE Magnus scheme. However, the nominal grid-control
changes do not measurably alter periods, and the effective GYRE spatial
grid remains to be independently verified. This is not a claim that the complete
pulsation calculation or stellar evolution is fully converged.

\subsection{Physical-state agreement does not imply evolutionary-rate convergence}
The nearly invariant radius of the modeled period crossings is an
expected consequence of selecting the same fundamental radial period
for the same stellar mass. The different period derivatives can
coexist with nearly coincident HR locations because period drift
measures a rate along the track rather than a static stellar state.
The age-matched radius--$Q_{\rm eff}$ decomposition shows that most of
the drift is carried by contraction in the five sampled sequences,
while the different helium abundances and surface rotation ratios
show that their internal evolutionary states differ. This identifies
\emph{where} the period sensitivity enters, not \emph{why} MESA's
timestep dependence has failed to plateau. Establishing the mechanism
requires checking the active timestep limiters, energy/mixing changes,
core state and blue-loop morphology across a stricter full-track ladder.

\subsection{Astrophysical limitations}
The models use a fixed mass and composition and disable winds. Their
blueward-crossing radii, effective temperatures and luminosities are
broadly comparable to the literature scales in Table~\ref{tab:obs},
but are not a joint fit to independent observations. For example, the
model radii are close to the compiled mean of $44.5\,\Rsun$, whereas
they exceed the SPIPS radius of $43.0\,\Rsun$. The modeled equilibrium
temperatures are about 63--80 K below the compiled mean of 5910 K.
Neither the adopted distances nor the phase-averaging conventions have
been homogenized, and the model range cannot supply an observational
error estimate. The SPIPS timing result has a much larger uncertainty
than the adopted Engle et al. result; both are context rather than a
new timing analysis. H~I observations also provide independent evidence
for a wind \citep{Matthews2012}, so the wind-free experiment should be
interpreted as an isolation of numerical and rotational effects, not a
complete evolutionary history for \dcep. Surface rotational velocity,
metallicity, distance, and the other stellar parameters remain to be
jointly constrained.
Previous empirical Fourier and radial-velocity studies provide related
constraints \citep{ElahiGull2026AAVSO,ElahiGull2026SPIPS}, while
nonlinear RSP investigations demonstrate that a good period fit does not
necessarily imply an acceptable light-curve amplitude or morphology
\citep{ElahiGull2026RSP,ElahiGull2026BANDS,ElahiGull2026FOURIER}.
Future work must also distinguish evolutionary secular drift from timing
jitter or other nonsecular effects \citep{Neilson2014Jitter} and assess
mass loss as an independent physical parameter
\citep{Marengo2010,Neilson2012Classical}.

\section{Conclusions}\label{sec:conclusion}
For the controlled rotating $5.23\,\Msun$ model family:
\begin{enumerate}
\item Baseline-resolution GYRE solutions show observed-period crossings
and a narrow apparent bracket of the measured negative $\dot P$ between
initial rotation fractions 0.150 and 0.155.
\item Direct evolution at the interpolated fraction 0.1522 fails to
reproduce the interpolated derivative; hence no unique rotation
calibration follows from the baseline sweep.
\item Local refinement and independent full-track refinement produce
significant changes in both the period minimum and $\dot P$.
\item In the full-track two-factor test, timestep refinement produces the
larger response, but a nonzero timestep--mesh interaction also occurs.
\item At the five modeled blueward period crossings, the radius changes
by less than $0.022\,R_\odot$ even though the evolutionary rates differ.
The age-matched radius term supplies approximately 87\% of the local
logarithmic period decline; this kinematic result does not identify the
source of the timestep sensitivity.
\item The fixed-structure comparison finds small GL4--GL6
period differences (at most $0.0053$ s) and blueward derivative changes
of at most $3.24\times10^{-5}$ s yr$^{-1}$ between GL2 and GL4.
This does not remove the larger evolutionary-timestep sensitivity.
\item No full-track convergence plateau, independently verified
spatial-grid convergence, or independently validated physical rotation
constraint has been established.
\end{enumerate}
The current calculations demonstrate the importance of explicit
numerical convergence tests when using a Cepheid's secular period change
to constrain stellar rotation. They motivate further timestep and
pulsation-solver validation before any precision rotation inference.

\section*{Data availability}
The numerical results are based on MESA evolutionary histories, GYRE
fundamental-mode periods, local crossing fits, and records of the
numerical settings. The original stellar profiles, restart models,
GYRE inputs, and HDF5 outputs are retained by the authors. The complete
computational inputs and raw outputs have not yet been deposited in a
public repository. Independent reproduction of the full evolutionary
and pulsation calculations requires these inputs and the corresponding
software environment.

\appendix
\section{Pulsation mode identification and crossing validation}\label{app:modes}
Each stellar structure used in the pulsation analysis was associated
with its corresponding MESA evolutionary profile using the profile
index (\texttt{profiles.index}). SHA-256 file checksums were used to
verify the identity of the input structures.

Only the fundamental radial mode, identified by the GYRE mode indices
$(\ell,n_{\rm pg},n_{\rm p},n_{\rm g})=(0,1,1,0)$, was retained.
Crossings of the observed pulsation period were identified through
sign changes in $P-\Pobs$ between consecutive sampled stellar
structures. Both decreasing-period and increasing-period branches
were examined. The principal analysis focuses on the decreasing-period
branch because it is consistent with the observed negative secular
period-change rate of \dcep.

For the full-track mesh-only refinement experiment
$(t,m)=(1.0,0.7)$, the seven-point quadratic fit did not provide a
unique acceptable solution for the redward crossing. Consequently,
no interpolated period derivative is reported for that particular fit.
This does not imply the absence of a sampled redward crossing.

\section{Scope of the numerical convergence tests}\label{app:scope}
The local-resolution experiment uses a common restart structure,
whereas each full-track experiment applies its resolution settings
from the beginning of the evolution and subsequently restarts from
its own stellar structure to obtain dense sampling. MESA model
numbers are therefore not equivalent identifiers of the physical
state across independent evolutionary sequences.
Successful completion of a GYRE calculation does not in itself
establish numerical convergence. The fixed-structure comparison
quantifies differences between the GL2, GL4, and GL6 integration
schemes. The effective spatial grids were not independently verified,
so spatial-grid convergence remains undetermined. Differences in
the construction of local redward fitting windows can also change
the inferred derivative at unchanged mode periods; this effect is
distinct from integration-scheme sensitivity.

\section{Structural diagnostics and limitations}
The HR diagram and crossing-state comparisons use the MESA
evolutionary histories of $R$, $L$, $T_{\rm eff}$, $Y_{\rm c}$,
and surface rotation. The period--radius--$Q_{\rm eff}$ decomposition
combines these histories with the GYRE fundamental-mode periods.
The absence of an independently verified effective pulsation grid
and a complete comparison of eigenfunction outputs limits the
interpretation of the grid-refinement experiment. The literature
comparison in Table~\ref{tab:obs} provides observational context,
not a joint observational likelihood or an independent validation
of the model family.

\bibliographystyle{unsrtnat}
\bibliography{references}
\end{document}